\documentclass[a4paper,11pt]{article}
\usepackage[utf8]{inputenc}
\usepackage{textcomp}
\usepackage{pos}
\usepackage{amsmath}

\title{Covariant Jet Momentum Broadening in QCD Effective Kinetic Theory}

\author*[a]{Isabella Danhoni}
\author[b]{Nicki Mullins}
\author[a]{Jorge Noronha}

\affiliation[a]{Illinois Center for Advanced Studies of the Universe, Department of Physics,\\
  University of Illinois Urbana-Champaign, Urbana, IL 61801, USA}
\affiliation[b]{Department of Physics, North Carolina State University, Raleigh, NC 27695, USA}

\emailAdd{idanhoni@illinois.edu}

\abstract{Jets probe the quark--gluon plasma at its earliest, most
far-from-equilibrium stages, when the medium is strongly flowing and highly
anisotropic. Medium-induced broadening is typically encoded in a single
scalar transport coefficient, the jet quenching parameter $\hat q$, which is
tied to a specific local rest frame and a single ``transverse'' plane. We
generalize $\hat q$ to a covariant rank-two tensor that emerges directly from
QCD effective kinetic theory as the momentum-space diffusion tensor for a
high-energy parton. We compute its non-equilibrium corrections within QCD
effective kinetic theory and discuss how our framework can be implemented in
jet-quenching simulations of flowing, out-of-equilibrium quark--gluon plasmas.}

\FullConference{The 13th International Conference on Hard and Electromagnetic Probes of High-Energy Nuclear Collisions (Hard Probes 2026)\\
  22--26 June 2026\\
  Nashville, Tennessee, USA}

\begin{document}
\maketitle

\section{Introduction}

The medium-induced momentum broadening of a high-energy parton is characterized by
the jet quenching parameter $\hat q$. This quantity has been computed in a wide range of theoretical frameworks, e.g.,
\cite{Baier:2000mf,Aurenche:2002pd,Arnold:2008vd,Caron-Huot:2008zna,Benzke:2012sz,DEramo:2012uzl,Kurkela:2018vqr,Ghiglieri:2015zma,Schlichting:2020lef,Boguslavski:2023waw,Boguslavski:2023alu,Barata:2025agq,Liu:2006ug,Casalderrey-Solana:2011dxg,Grefa:2022sav,Khan:2026uqc, DEramo:2010wup,Laine:2013apa,Panero:2013pla,Kumar:2020wvb}. Phenomenological estimates of the jet quenching parameter from model-to-data comparisons have also been carried out by the JET \cite{Burke:2013yra,Xu:2014tda} and JETSCAPE \cite{JETSCAPE:2021ehl} collaborations. More generally, jet momentum broadening can be described by a tensor $\hat q^{ij}$ \cite{Salgado:2003gb,Caron-Huot:2008zna,Ghiglieri:2018dib,Boguslavski:2023alu,Boguslavski:2023waw}, which measures the rate
at which momentum fluctuations accumulate along the trajectory of this highly energetic parton. 

In an isotropic, homogeneous plasma in equilibrium, the only preferred
direction is that of the jet, $\hat n$. Rotational symmetry about this axis
then reduces the spatial broadening tensor to two scalar functions, a
transverse coefficient $\hat q_\perp$ and a longitudinal coefficient
$\hat q_\parallel$~\cite{Boguslavski:2023fdm,Barata:2024xwy,Barata:2025agq, Danhoni:2026gve}. However, in heavy-ion collisions the medium is neither isotropic nor homogeneous, and it is generally not in equilibrium. Consequently, symmetry no longer enforces a diagonal momentum-broadening tensor, and the viscous hydrodynamic medium is expected to induce non-trivial anisotropic contributions to $\hat q^{ij}$. A direct connection between jet momentum broadening and the dissipative currents that characterize the viscous evolution of the relativistically expanding QGP in hydrodynamic simulations has so far remained elusive; in this work, we provide this missing link. This is particularly important for phenomenology, since
hydrodynamic simulations provide the local dissipative fields of the
medium, such as the shear-stress tensor $\pi^{\mu\nu}(x)$. It also opens the possibility of using jets to probe the dissipative state of the hydrodynamic medium in heavy-ion collisions.

\bigskip

\noindent
\emph{Notation:} We use the $(-,+,+,+)$ metric signature
and natural units $\hbar = c = k_{B} = 1$. Momentum 4-vectors are denoted by $K^\mu = (k^0,\mathbf{k})$, and $U^\mu$ is the medium's 4-velocity.  We also adopt angle brackets to denote symmetric, traceless projections orthogonal to the
fluid 4-velocity:  $A^{\langle\mu\rangle} = \Delta^\mu_{\;\nu}A^\nu$, and
$\Delta_{\mu\nu}=g_{\mu\nu}+U_\mu U_\nu$.

\section{QCD Kinetic Theory and the 14-Moment Approximation}

In kinetic theory, the jet is treated as a tagged, dilute probe with momentum $P^\mu$ propagating through a medium described by single-particle
distribution functions \cite{Boguslavski:2023alu}. Jet momentum broadening then results from the cumulative effect of microscopic scatterings with medium constituents \cite{Caron-Huot:2008zna,Danhoni:2026gve,Barata:2024xwy}, and $\hat q^{ij}$ reads
\begin{equation}
\begin{split}
\hat q^{ij}
&=
\frac{(2\pi)^4}{4 p \nu_a}
\sum_{bcd}
\int d\Gamma_{k p' k'} \delta^{(4)}(P+K-P'-K') \left| \mathcal{M}^{ab}_{cd} \right|^2  q^i q^j \,
  f_b(X,K)
\tilde f_c(X,P')
\tilde f_d(X,K') \,,
\end{split}
\label{eq:qhat_def}
\end{equation}
where $Q^\mu=P'^\mu-P^\mu$, $p=|\mathbf p|$, $\nu_a$ is the color degeneracy
of the jet parton, $\tilde f=1\pm f$ for bosons/fermions, and $d\Gamma_{kp'k'}$
is the Lorentz-invariant phase space of the integrated momenta. For
$p\to\infty$, broadening is dominated by logarithmically enhanced small-angle
$t$-channel scatterings~\cite{Arnold:2000dr,Boguslavski:2023waw}. We use the
HTL-screened QCD matrix
element~\cite{Arnold:2003zc,Kurkela:2018oqw,Schlichting:2020lef} in the
$\xi$-screening prescription of Ref.~\cite{AbraaoYork:2014hbk}, as derived
for jet momentum broadening in Ref.~\cite{Boguslavski:2023waw}. 

To incorporate deviations from equilibrium in jet momentum broadening, we expand $f_b(X,K)$ around local equilibrium as
\begin{align}
f_b(X,K) = f_{0,b}(X,K) + \delta f_b(X,K)= f_{0,b}(X,K)\left[1+\tilde{f}_{0,b}(X,K)\phi_k\right],
\label{eq:distr_func}
\end{align}
where $f_{0,b}(X,K) = 1/\left(\exp\!\left[\beta\,E_\mathbf{k}\right] \mp 1\right)$ denotes the local equilibrium distribution, $E_\mathbf{k} = -U_\mu K^\mu$, and $\beta = 1/T$ is the inverse temperature. The scalar function $\phi_k$ thus encodes all the non-equilibrium contributions coming from the medium. 
This implies that one can write $\hat q^{ij}
=
\hat q^{ij}_{\rm eq}
+
\delta \hat q^{ij}$, where the equilibrium piece is
simply given by replacing $f$ by the equilibrium thermal distribution $f_0$ in Eq.~\eqref{eq:qhat_def}.
For small deviations from equilibrium, $\delta \hat q^{ij}$ collects all contributions that are \emph{linear} in out-of-equilibrium deviations 
$\delta f$, which we write as
\begin{align}
\delta \hat q^{ij}&
=
\frac{(2\pi)^4}{4 p\, \nu_a}
\sum_{bcd}
\int d\Gamma_{k p' k'}\delta^{(4)}(P+K-P'-K')
 q^i q^j \left| \mathcal{M}^{ab}_{cd} \right|^2
\left[
f^b_{0k} f^d_{0k'} \tilde f^d_{0k'} \phi_{k'} + f^b_{0k} \tilde f^b_{0k}  \tilde f^d_{0k'} \phi_k
\right].
\label{eq:define_delta_qij}
\end{align}

Following Ref.~\cite{Denicol:2012cn}, we go beyond previous works by expanding $\phi_k$ in a \textit{complete and orthogonal} basis formed by the irreducible tensors constructed using $K^\mu$, $U^\mu$, and the metric $g_{\mu\nu}$.
The expansion then reads
\begin{align}
\phi_k =
\sum_{\ell=0}^{\infty}\sum_{n=0}^{N_\ell}
\mathcal H_{\mathbf k n}^{(\ell)}\,
\rho_n^{\mu_1\cdots\mu_\ell}
K_{\langle\mu_1}\cdots K_{\mu_\ell\rangle},
\end{align}
where the moments are defined as
\begin{equation}
\rho_n^{\mu_1\cdots\mu_\ell}(X) = \int \frac{d^3\mathbf k}{(2\pi)^3 k^0}  E_\mathbf{k}^n\, K^{\langle\mu_1}\cdots K^{\mu_\ell\rangle}\,\delta f(X,K),
\end{equation}
with $\mathcal H_{\mathbf k n}^{(\ell)}$ being polynomials that depend only
on $E_\mathbf k$, and 
the integer $\ell$ labels the rank of the irreducible tensors \cite{Denicol:2012cn}. Typical matching conditions for the hydrodynamic fields (Landau matching \cite{Rocha:2023ilf}) correspond to setting $\rho_1=\rho_2=\rho_1^\mu=0$; in this notation, the shear-stress tensor is $\pi^{\mu\nu} = \rho_0^{\mu\nu}$ \cite{Denicol:2012cn}.  

The moments obey an infinite hierarchy of coupled equations that follows
from the Boltzmann equation~\cite{Denicol:2012cn}, and any truncation of this
hierarchy yields a corresponding approximation for $\delta\hat q^{ij}$.
We use the 14-moment closure~\cite{IsraelStewart1979,UdeyIsrael1982},
which keeps only moments of rank $\ell\le2$ and is the lowest-order
truncation that leads to causal and stable
hydrodynamics~\cite{Rocha:2023ilf}. Because the same closure underlies
standard viscous hydrodynamic simulations, $\delta\hat q^{ij}$ can be
evaluated directly with their output; higher moments can be added
systematically~\cite{Denicol:2012cn}.

We restrict to massless particles with no net conserved charge
($\mu_B=0$) and use Landau matching. Each choice removes one dissipative
current: Landau matching sets the energy diffusion to zero, the absence
of net charge eliminates particle diffusion, and conformality gives
$\Pi=0$ (up to running-coupling effects~\cite{Arnold:2006fz}, neglected
here). Only the shear-stress tensor $\pi^{\mu\nu}$ survives, and the
14-moment ansatz reduces to
\begin{equation}
\phi_k=\frac{\pi_{\mu\nu}K^\mu K^\nu}{2J_{42}}\,,
\label{eq:connects_deltaq_ij_and_pi_ij}
\end{equation}
with $J_{42}$ a thermodynamic integral defined in~\cite{Denicol:2012cn}. Therefore, using \eqref{eq:define_delta_qij} and \eqref{eq:connects_deltaq_ij_and_pi_ij}, the non-equilibrium corrections to jet momentum broadening generated by the medium can be written directly in terms of $\pi^{\mu\nu}$.

\section{Results}
We perform the calculation of $\hat q^{ij}$ in the fluid local rest frame (LRF) where
$U^\mu=(1,\mathbf{0})$, the shear tensor is purely spatial
$\pi^{0\mu}=0$ and $\phi_k = \pi_{ij} k^i k^j/(2J_{42})$ (with $\pi^{ij}\delta_{ij}=0$). We denote the jet direction by $\hat{n}$, so that $P^\mu = (E_\mathbf p,p \,\hat{n})$. 
Due to rotational symmetry in the LRF, the equilibrium jet momentum broadening tensor  is restricted to two independent scalar quantities, $\hat q_\perp^{\rm eq}$ and $\hat q_\parallel^{\rm eq}$, which encode the transverse and longitudinal momentum broadening of the jet in equilibrium, respectively. Within the HTL approximation, we recover the values from the literature \cite{Ghiglieri:2015zma}. Working in linear response around local equilibrium, Eq.~\eqref{eq:define_delta_qij} implies that
\begin{equation}
\delta \hat q^{ij}
=
\mathcal{K}^{ijab}\,
\pi_{ab}.
\label{eq:deltaqhat_linear}
\end{equation}
The response tensor 
$\mathcal{K}^{ijab}$ is fixed by the collision kernel and can be interpreted as the jet--medium susceptibility tensor. In the LRF
it can depend only on $\delta^{ij}$ and the jet direction $\hat n^i$, and
it is symmetric under $i\leftrightarrow j$ and $a\leftrightarrow b$;
terms proportional to $\delta^{ab}$ drop out because $\pi^{ab}$ is
traceless, which leads to
\begin{align}
\delta \hat q^{ij}=
\alpha\,\pi^{ij}
+
\beta\,\delta^{ij}\,\hat n^a \hat n^b \pi_{ab}+
\gamma\,
\left(
\hat n^i \pi^{j a}\hat n_a
+
\hat n^j \pi^{i a}\hat n_a
+
\hat n^i \hat n^j \hat n^a \hat n^b \pi_{ab}
\right),
\label{eq:deltaqijfull}
\end{align}
where the Lorentz scalar coefficients $\alpha$, $\beta$, and $\gamma$ encode the microscopic dynamics and depend on the interactions between the jet and the medium. We remark that Eq.~\eqref{eq:deltaqijfull} follows solely from rotational symmetry
in the local rest frame and linearity in the shear-stress tensor. Thus, the tensorial structure itself is model independent and therefore must arise in any framework describing the linear non-equilibrium response of jet momentum broadening to $\pi^{ij}$; only the values of the scalar coefficients are framework dependent.

\begin{figure}[t]
    \centering
    \includegraphics[width=0.5\linewidth]{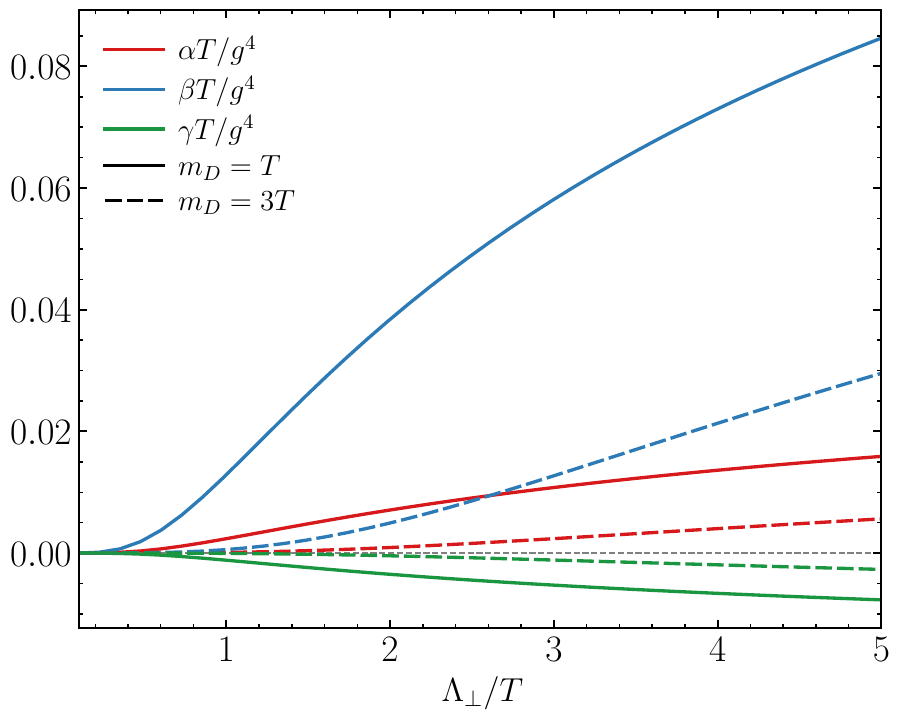}
    \caption{Shear-response coefficients $\alpha$, $\beta$, and $\gamma$ of
Eq.~\eqref{eq:deltaqijfull}, in units of $g^4/T$, versus the upper cutoff
$\Lambda_\perp$ on the transverse momentum exchange, for a purely gluonic
medium with screened $t$-channel gluon exchange. Solid (dashed) curves:
$m_D=T$ ($m_D=3T$). Explicit expressions are given
in Ref.~\cite{Danhoni:2026wjl}.}
    \label{fig:alfa}
\end{figure}

The explicit expressions for the coefficients $\alpha$, $\beta$, and $\gamma$ in QCD effective kinetic theory are given in Ref.~\cite{Danhoni:2026wjl} and are shown in Fig.~\ref{fig:alfa}. The coefficient $\alpha$ corresponds to
the \textit{direct shear imprint channel}, describing a direct transfer of the medium anisotropy into the jet-broadening tensor; $\beta$ modifies the overall
magnitude of spatial momentum broadening in proportion to the projection
of the shear-stress tensor along the jet direction, which can be interpreted as an \textit{isotropic spatial shift} of the
broadening strength in the fluid rest frame; and $\gamma$, the \textit{jet-direction--selective channel}, modifies momentum broadening along the jet direction relative to
the transverse directions in momentum space.

Defining the unit spacelike vector $N^\mu\equiv P^{\langle\mu\rangle}/p$,
with $P^{\langle\mu\rangle}=\Delta^\mu_{\;\nu}P^\nu$, such that
$N^\mu=(0,\hat n)$ in the LRF, the linear response to shear reads
\begin{equation}
\begin{split}
\delta\hat q^{\mu\nu}=\;&\alpha\,\pi^{\mu\nu}
+\beta\,\Delta^{\mu\nu}\,N^\alpha N^\beta\pi_{\alpha\beta}
+\gamma\left(N^{\mu}\pi^{\nu\alpha}N_\alpha+N^{\nu}\pi^{\mu\alpha}N_\alpha
+N^{\mu}N^{\nu}N^\alpha N^\beta\pi_{\alpha\beta}\right)\\
&+\kappa\left(U^{\mu}\pi^{\nu\alpha}N_\alpha+U^{\nu}\pi^{\mu\alpha}N_\alpha\right),
\end{split}
\end{equation}
whose spatial components in the LRF reduce to Eq.~\eqref{eq:deltaqijfull}.
The last structure generates mixed components
$\delta\hat q^{0i}\propto\pi^{ia}\hat n_a$. Energy--momentum correlations
are already present in equilibrium, where rotational symmetry forces
$\hat q^{0i}_{\rm eq}\propto\hat n^i$; shear additionally correlates the
energy transfer with momentum transfer transverse to the jet direction.
The full covariant analysis will be presented in work in preparation.

\section{Conclusions}

We developed a systematic framework to compute
out-of-equilibrium jet momentum broadening in QCD effective kinetic theory, which connects microscopic jet momentum broadening to macroscopic viscous fluid dynamics through a moment expansion of the medium distribution function. This work provides
a practical framework for incorporating viscous corrections from
hydrodynamic simulations into jet broadening phenomenology. Within the standard
14-moment approximation, for a massless system at vanishing baryon
chemical potential, the leading non-equilibrium correction to the
broadening tensor is controlled by the shear-stress tensor
$\pi^{\mu\nu}$.
Importantly, the tensor decomposition itself is fixed by general
symmetry arguments and is therefore not specific to kinetic theory. QCD effective kinetic theory is used here to evaluate the corresponding microscopic coefficients, and alternative approaches may offer complementary descriptions of the underlying microscopic dynamics.

\section*{Acknowledgments}
I.D. and J.N. were
partly supported by the U.S. Department of Energy (DOE) Nuclear Science Grant No. DE-SC0023861 and by
the National Science Foundation (NSF) within the framework of the MUSES collaboration, under grant number
OAC-2103680.
N.M. was partially
supported by the U.S. DOE, Office of Nuclear Physics, Contract DE-FG02-03ER41260.
Any opinions, findings, and conclusions
or recommendations expressed in this material are those
of the author(s) and do not necessarily reflect the views of
the National Science Foundation or the U.S. Department of Energy.

\bibliographystyle{JHEP}
\bibliography{main-6}

\providecommand{\href}[2]{#2}\begingroup\raggedright\begin{thebibliography}{10}

\bibitem{Baier:2000mf}
R.~Baier, D.~Schiff and B.G.~Zakharov, \emph{{Energy loss in perturbative QCD}}, \href{https://doi.org/10.1146/annurev.nucl.50.1.37}{\emph{Ann. Rev. Nucl. Part. Sci.} {\bfseries 50} (2000) 37} [\href{https://arxiv.org/abs/hep-ph/0002198}{{\ttfamily hep-ph/0002198}}].

\bibitem{Aurenche:2002pd}
P.~Aurenche, F.~Gelis and H.~Zaraket, \emph{{A Simple sum rule for the thermal gluon spectral function and applications}}, \href{https://doi.org/10.1088/1126-6708/2002/05/043}{\emph{JHEP} {\bfseries 05} (2002) 043} [\href{https://arxiv.org/abs/hep-ph/0204146}{{\ttfamily hep-ph/0204146}}].

\bibitem{Arnold:2008vd}
P.B.~Arnold and W.~Xiao, \emph{{High-energy jet quenching in weakly-coupled quark-gluon plasmas}}, \href{https://doi.org/10.1103/PhysRevD.78.125008}{\emph{Phys. Rev. D} {\bfseries 78} (2008) 125008} [\href{https://arxiv.org/abs/0810.1026}{{\ttfamily 0810.1026}}].

\bibitem{Caron-Huot:2008zna}
S.~Caron-Huot, \emph{{O(g) plasma effects in jet quenching}}, \href{https://doi.org/10.1103/PhysRevD.79.065039}{\emph{Phys. Rev. D} {\bfseries 79} (2009) 065039} [\href{https://arxiv.org/abs/0811.1603}{{\ttfamily 0811.1603}}].

\bibitem{Benzke:2012sz}
M.~Benzke, N.~Brambilla, M.A.~Escobedo and A.~Vairo, \emph{{Gauge invariant definition of the jet quenching parameter}}, \href{https://doi.org/10.1007/JHEP02(2013)129}{\emph{JHEP} {\bfseries 02} (2013) 129} [\href{https://arxiv.org/abs/1208.4253}{{\ttfamily 1208.4253}}].

\bibitem{DEramo:2012uzl}
F.~D'Eramo, M.~Lekaveckas, H.~Liu and K.~Rajagopal, \emph{{Momentum Broadening in Weakly Coupled Quark-Gluon Plasma (with a view to finding the quasiparticles within liquid quark-gluon plasma)}}, \href{https://doi.org/10.1007/JHEP05(2013)031}{\emph{JHEP} {\bfseries 05} (2013) 031} [\href{https://arxiv.org/abs/1211.1922}{{\ttfamily 1211.1922}}].

\bibitem{Kurkela:2018vqr}
A.~Kurkela, A.~Mazeliauskas, J.-F.~Paquet, S.~Schlichting and D.~Teaney, \emph{{Effective kinetic description of event-by-event pre-equilibrium dynamics in high-energy heavy-ion collisions}}, \href{https://doi.org/10.1103/PhysRevC.99.034910}{\emph{Phys. Rev. C} {\bfseries 99} (2019) 034910} [\href{https://arxiv.org/abs/1805.00961}{{\ttfamily 1805.00961}}].

\bibitem{Ghiglieri:2015zma}
J.~Ghiglieri and D.~Teaney, \emph{{Parton energy loss and momentum broadening at NLO in high temperature QCD plasmas}}, \href{https://doi.org/10.1142/S0218301315300131}{\emph{Int. J. Mod. Phys. E} {\bfseries 24} (2015) 1530013} [\href{https://arxiv.org/abs/1502.03730}{{\ttfamily 1502.03730}}].

\bibitem{Schlichting:2020lef}
S.~Schlichting and I.~Soudi, \emph{{Medium-induced fragmentation and equilibration of highly energetic partons}}, \href{https://doi.org/10.1007/JHEP07(2021)077}{\emph{JHEP} {\bfseries 07} (2021) 077} [\href{https://arxiv.org/abs/2008.04928}{{\ttfamily 2008.04928}}].

\bibitem{Boguslavski:2023waw}
K.~Boguslavski, A.~Kurkela, T.~Lappi, F.~Lindenbauer and J.~Peuron, \emph{{Jet quenching parameter in QCD kinetic theory}}, \href{https://doi.org/10.1103/PhysRevD.110.034019}{\emph{Phys. Rev. D} {\bfseries 110} (2024) 034019} [\href{https://arxiv.org/abs/2312.00447}{{\ttfamily 2312.00447}}].

\bibitem{Boguslavski:2023alu}
K.~Boguslavski, A.~Kurkela, T.~Lappi, F.~Lindenbauer and J.~Peuron, \emph{{Jet momentum broadening during initial stages in heavy-ion collisions}}, \href{https://doi.org/10.1016/j.physletb.2024.138525}{\emph{Phys. Lett. B} {\bfseries 850} (2024) 138525} [\href{https://arxiv.org/abs/2303.12595}{{\ttfamily 2303.12595}}].

\bibitem{Barata:2025agq}
J.~Barata, K.~Boguslavski, F.~Lindenbauer and A.V.~Sadofyev, \emph{{Jet quenching in out-of-equilibrium QCD matter}}, \href{https://doi.org/10.1103/q8bb-qlm8}{\emph{Phys. Rev. D} {\bfseries 113} (2026) 114009} [\href{https://arxiv.org/abs/2511.07519}{{\ttfamily 2511.07519}}].

\bibitem{Liu:2006ug}
H.~Liu, K.~Rajagopal and U.A.~Wiedemann, \emph{{Calculating the jet quenching parameter from AdS/CFT}}, \href{https://doi.org/10.1103/PhysRevLett.97.182301}{\emph{Phys. Rev. Lett.} {\bfseries 97} (2006) 182301} [\href{https://arxiv.org/abs/hep-ph/0605178}{{\ttfamily hep-ph/0605178}}].

\bibitem{Casalderrey-Solana:2011dxg}
J.~Casalderrey-Solana, H.~Liu, D.~Mateos, K.~Rajagopal and U.~Achim~Wiedemann, \emph{{Gauge/String Duality, Hot QCD and Heavy Ion Collisions}}, Cambridge University Press (2014), \href{https://doi.org/10.1017/9781009403504}{10.1017/9781009403504}, [\href{https://arxiv.org/abs/1101.0618}{{\ttfamily 1101.0618}}].

\bibitem{Grefa:2022sav}
J.~Grefa, M.~Hippert, J.~Noronha, J.~Noronha-Hostler, I.~Portillo, C.~Ratti et~al., \emph{{Transport coefficients of the quark-gluon plasma at the critical point and across the first-order line}}, \href{https://doi.org/10.1103/PhysRevD.106.034024}{\emph{Phys. Rev. D} {\bfseries 106} (2022) 034024} [\href{https://arxiv.org/abs/2203.00139}{{\ttfamily 2203.00139}}].

\bibitem{Khan:2026uqc}
M.R.~Khan, A.~Nascimento, Y.~Yang, J.~Grefa, M.~Hippert, J.~Noronha et~al., \emph{{Uncertainty quantification of holographic transport and energy loss for the hot and baryon-dense QGP}}, \href{https://doi.org/10.1103/tyhc-b453}{\emph{Phys. Rev. D} {\bfseries 114} (2026) 074006} [\href{https://arxiv.org/abs/2603.20482}{{\ttfamily 2603.20482}}].

\bibitem{DEramo:2010wup}
F.~D'Eramo, H.~Liu and K.~Rajagopal, \emph{{Transverse Momentum Broadening and the Jet Quenching Parameter, Redux}}, \href{https://doi.org/10.1103/PhysRevD.84.065015}{\emph{Phys. Rev. D} {\bfseries 84} (2011) 065015} [\href{https://arxiv.org/abs/1006.1367}{{\ttfamily 1006.1367}}].

\bibitem{Laine:2013apa}
M.~Laine and A.~Rothkopf, \emph{{Towards understanding thermal jet quenching via lattice simulations}}, \href{https://doi.org/10.22323/1.187.0174}{\emph{PoS} {\bfseries LATTICE2013} (2014) 174} [\href{https://arxiv.org/abs/1310.2413}{{\ttfamily 1310.2413}}].

\bibitem{Panero:2013pla}
M.~Panero, K.~Rummukainen and A.~Sch{\"a}fer, \emph{{Lattice Study of the Jet Quenching Parameter}}, \href{https://doi.org/10.1103/PhysRevLett.112.162001}{\emph{Phys. Rev. Lett.} {\bfseries 112} (2014) 162001} [\href{https://arxiv.org/abs/1307.5850}{{\ttfamily 1307.5850}}].

\bibitem{Kumar:2020wvb}
A.~Kumar, A.~Majumder and J.H.~Weber, \emph{{Jet transport coefficient q{\textasciicircum} in lattice QCD}}, \href{https://doi.org/10.1103/PhysRevD.106.034505}{\emph{Phys. Rev. D} {\bfseries 106} (2022) 034505} [\href{https://arxiv.org/abs/2010.14463}{{\ttfamily 2010.14463}}].

\bibitem{Burke:2013yra}
{\scshape JET} collaboration, \emph{{Extracting the jet transport coefficient from jet quenching in high-energy heavy-ion collisions}}, \href{https://doi.org/10.1103/PhysRevC.90.014909}{\emph{Phys. Rev. C} {\bfseries 90} (2014) 014909} [\href{https://arxiv.org/abs/1312.5003}{{\ttfamily 1312.5003}}].

\bibitem{Xu:2014tda}
J.~Xu, J.~Liao and M.~Gyulassy, \emph{{Consistency of Perfect Fluidity and Jet Quenching in semi-Quark-Gluon Monopole Plasmas}}, \href{https://doi.org/10.1088/0256-307X/32/9/092501}{\emph{Chin. Phys. Lett.} {\bfseries 32} (2015) 092501} [\href{https://arxiv.org/abs/1411.3673}{{\ttfamily 1411.3673}}].

\bibitem{JETSCAPE:2021ehl}
{\scshape JETSCAPE} collaboration, \emph{{Determining the jet transport coefficient $\hat{q}$ from inclusive hadron suppression measurements using Bayesian parameter estimation}}, \href{https://doi.org/10.1103/PhysRevC.104.024905}{\emph{Phys. Rev. C} {\bfseries 104} (2021) 024905} [\href{https://arxiv.org/abs/2102.11337}{{\ttfamily 2102.11337}}].

\bibitem{Salgado:2003gb}
C.A.~Salgado and U.A.~Wiedemann, \emph{{Calculating quenching weights}}, \href{https://doi.org/10.1103/PhysRevD.68.014008}{\emph{Phys. Rev. D} {\bfseries 68} (2003) 014008} [\href{https://arxiv.org/abs/hep-ph/0302184}{{\ttfamily hep-ph/0302184}}].

\bibitem{Ghiglieri:2018dib}
J.~Ghiglieri, G.D.~Moore and D.~Teaney, \emph{{QCD Shear Viscosity at (almost) NLO}}, \href{https://doi.org/10.1007/JHEP03(2018)179}{\emph{JHEP} {\bfseries 03} (2018) 179} [\href{https://arxiv.org/abs/1802.09535}{{\ttfamily 1802.09535}}].

\bibitem{Boguslavski:2023fdm}
K.~Boguslavski, A.~Kurkela, T.~Lappi, F.~Lindenbauer and J.~Peuron, \emph{{Heavy quark diffusion coefficient in heavy-ion collisions via kinetic theory}}, \href{https://doi.org/10.1103/PhysRevD.109.014025}{\emph{Phys. Rev. D} {\bfseries 109} (2024) 014025} [\href{https://arxiv.org/abs/2303.12520}{{\ttfamily 2303.12520}}].

\bibitem{Barata:2024xwy}
J.~Barata, S.~Hauksson, X.~Mayo~L{\'o}pez and A.V.~Sadofyev, \emph{{Jet quenching in the glasma phase: Medium-induced radiation}}, \href{https://doi.org/10.1103/PhysRevD.110.094055}{\emph{Phys. Rev. D} {\bfseries 110} (2024) 094055} [\href{https://arxiv.org/abs/2406.07615}{{\ttfamily 2406.07615}}].

\bibitem{Danhoni:2026gve}
I.~Danhoni, N.~Mullins and J.~Noronha, \emph{{Covariant diffusion tensor for jet momentum broadening out of equilibrium}},  \href{https://arxiv.org/abs/2603.00844}{{\ttfamily 2603.00844}}.

\bibitem{Arnold:2000dr}
P.B.~Arnold, G.D.~Moore and L.G.~Yaffe, \emph{{Transport coefficients in high temperature gauge theories. 1. Leading log results}}, \href{https://doi.org/10.1088/1126-6708/2000/11/001}{\emph{JHEP} {\bfseries 11} (2000) 001} [\href{https://arxiv.org/abs/hep-ph/0010177}{{\ttfamily hep-ph/0010177}}].

\bibitem{Arnold:2003zc}
P.B.~Arnold, G.D.~Moore and L.G.~Yaffe, \emph{{Transport coefficients in high temperature gauge theories. 2. Beyond leading log}}, \href{https://doi.org/10.1088/1126-6708/2003/05/051}{\emph{JHEP} {\bfseries 05} (2003) 051} [\href{https://arxiv.org/abs/hep-ph/0302165}{{\ttfamily hep-ph/0302165}}].

\bibitem{Kurkela:2018oqw}
A.~Kurkela and A.~Mazeliauskas, \emph{{Chemical equilibration in weakly coupled QCD}}, \href{https://doi.org/10.1103/PhysRevD.99.054018}{\emph{Phys. Rev. D} {\bfseries 99} (2019) 054018} [\href{https://arxiv.org/abs/1811.03068}{{\ttfamily 1811.03068}}].

\bibitem{AbraaoYork:2014hbk}
M.C.~Abraao~York, A.~Kurkela, E.~Lu and G.D.~Moore, \emph{{UV cascade in classical Yang-Mills theory via kinetic theory}}, \href{https://doi.org/10.1103/PhysRevD.89.074036}{\emph{Phys. Rev. D} {\bfseries 89} (2014) 074036} [\href{https://arxiv.org/abs/1401.3751}{{\ttfamily 1401.3751}}].

\bibitem{Denicol:2012cn}
G.S.~Denicol, H.~Niemi, E.~Molnar and D.H.~Rischke, \emph{{Derivation of transient relativistic fluid dynamics from the Boltzmann equation}}, \href{https://doi.org/10.1103/PhysRevD.85.114047}{\emph{Phys. Rev. D} {\bfseries 85} (2012) 114047} [\href{https://arxiv.org/abs/1202.4551}{{\ttfamily 1202.4551}}].

\bibitem{Rocha:2023ilf}
G.S.~Rocha, D.~Wagner, G.S.~Denicol, J.~Noronha and D.H.~Rischke, \emph{{Theories of Relativistic Dissipative Fluid Dynamics}}, \href{https://doi.org/10.3390/e26030189}{\emph{Entropy} {\bfseries 26} (2024) 189} [\href{https://arxiv.org/abs/2311.15063}{{\ttfamily 2311.15063}}].

\bibitem{IsraelStewart1979}
W.~Israel and J.M.~Stewart, \emph{Transient relativistic thermodynamics and kinetic theory}, {\emph{Annals of Physics} {\bfseries 118} (1979) 341}.

\bibitem{UdeyIsrael1982}
N.~Udey and W.~Israel, \emph{General relativistic radiative transfer: The 14-moment approximation}, {\emph{Monthly Notices of the Royal Astronomical Society} {\bfseries 199} (1982) 1137}.

\bibitem{Arnold:2006fz}
P.B.~Arnold, C.~Dogan and G.D.~Moore, \emph{{The Bulk Viscosity of High-Temperature QCD}}, \href{https://doi.org/10.1103/PhysRevD.74.085021}{\emph{Phys. Rev. D} {\bfseries 74} (2006) 085021} [\href{https://arxiv.org/abs/hep-ph/0608012}{{\ttfamily hep-ph/0608012}}].

\bibitem{Danhoni:2026wjl}
I.~Danhoni, N.~Mullins and J.~Noronha, \emph{{Jet Momentum Broadening in Viscous QCD Matter: A Moment Expansion Approach}},  \href{https://arxiv.org/abs/2605.12791}{{\ttfamily 2605.12791}}.

\end{thebibliography}\endgroup

\end{document}